\ifdefined\newcounteralias
  \makeatletter
  \AddToHook{package/thmtools/after}{%
    \IfPackageAtLeastTF{thmtools}{2023/05/05}{}{%
      \renewcommand*\thmt@autorefsetup{%
        \@xa\def\csname\thmt@envname autorefname\@xa\endcsname\@xa{\thmt@thmname}}%
    }%
  }
  \makeatother
\fi
\documentclass[a4paper,USenglish,cleveref,autoref,thm-restate]{lipics-v2021}

\pdfoutput=1 
\hideLIPIcs
\AtBeginDocument{\hypersetup{pdfsubject={Rate-monotonic scheduling with release jitter}}}

\title{Extending the Liu--Layland Bound to Release Jitter}

\author{Max A. Deppert}{Kiel University, Germany}{max.deppert@cs.uni-kiel.de}{https://orcid.org/0000-0003-3083-7998}{
}

\author{Klaus Jansen}{Kiel University, Germany}{kj@informatik.uni-kiel.de}{https://orcid.org/0000-0001-8358-6796}{
}

\author{Yan Loose}{Kiel University, Germany}{stu240172@mail.uni-kiel.de}{https://orcid.org/0009-0001-6624-5639}{
}

\author{Lis Pirotton}{Kiel University, Germany}{lpi@informatik.uni-kiel.de}{https://orcid.org/0009-0001-4984-3696}{}

\author{Nils Schiller}{Kiel University, Germany}{stu239554@mail.uni-kiel.de}{https://orcid.org/0009-0005-1864-5493}{
}

\authorrunning{M.\,A. Deppert, K. Jansen, Y. Loose, L. Pirotton, and N. Schiller} 

\Copyright{Max A. Deppert, Klaus Jansen, Yan Loose, Lis Pirotton, and Nils Schiller} 

\funding{Funded by the Deutsche Forschungsgemeinschaft (DFG, German Research Foundation) – Project number 528381760.}

\ccsdesc[100]{Software and its engineering~Real-time schedulability}

\keywords{Real-time scheduling, rate-monotonic scheduling, release jitter, utilization bounds, schedulability analysis, NP-completeness}

\category{} 

\relatedversion{} 

\nolinenumbers 

\EventEditors{John Q. Open and Joan R. Access}
\EventNoEds{2}
\EventLongTitle{42nd Conference on Very Important Topics (CVIT 2016)}
\EventShortTitle{CVIT 2016}
\EventAcronym{CVIT}
\EventYear{2016}
\EventDate{December 24--27, 2016}
\EventLocation{Little Whinging, United Kingdom}
\EventLogo{}
\SeriesVolume{42}
\ArticleNo{23}

\usepackage{tikz}

\tikzset{schedule/.style={>=stealth, y=0.61cm}}
\newcommand{\schedrow}[4][0]{
  \draw[gray] (#1,#2) -- (#3,#2);
  \node[left] at ([xshift=-0.18cm]#1,#2) {#4}}
\newcommand{\schedaxis}[2]{
  \draw (0,#1+0.2) -- (0,#2-0.2) node[below] {$0$}}
\newcommand{\schedjob}[4]{
  \draw[fill=#4] (#2,#1-0.15) rectangle (#3,#1+0.15)}
\newcommand{\schedrelease}[2]{
  \draw[->] (#2,#1-0.6) -- (#2,#1-0.15)}
\newcommand{\schedtick}[3]{
  \draw (#2,#1+0.2) -- (#2,#1-0.2) node[below] {#3}}
\newcommand{\schedinterval}[4]{
  \draw[|-|] (#2,#1-0.5) -- (#3,#1-0.5) node[midway, below] {#4}}
\usepackage{mathtools}
\usepackage{booktabs}
\usepackage{microtype}

\newcommand{\task}[1]{\tau_{#1}}
\newcommand{\taskset}{\boldsymbol{\tau}}
\newcommand{\wcet}[1]{C_{#1}}
\newcommand{\period}[1]{T_{#1}}
\newcommand{\deadline}[1]{D_{#1}}
\newcommand{\util}[1]{U_{#1}}
\newcommand{\utiltotal}{U}

\newcommand{\rms}{\textup{RMS}}
\newcommand{\rt}[1]{R_{#1}}
\newcommand{\jitter}[1]{J_{#1}}
\newcommand{\hp}[1]{\mathrm{hp}(#1)}

\newcommand{\NP}{\mathrm{NP}}

\begin{document}

\maketitle

\begin{abstract}
 We study the problem of rate-monotonic scheduling of independent sporadic tasks with implicit deadlines and release jitter on a single preemptive processor.
 Each task has execution time $\wcet{i}$, period $\period{i}$ and release jitter $0 \leq \jitter{i} \leq \period{i} - \wcet{i}$.
 Without the additional constraint of jitter, the classical Liu and Layland bound guarantees schedulability for every set of $n$ tasks with total
 utilization of at most $n(2^{1/n} - 1)$. We show that no bound using only utilization as a parameter can give such a guarantee under release jitter.
 For any fixed rational $c > 0$, deciding schedulability is weakly $\NP$-complete even for task sets of total utilization at most $c$ in which at most one task has nonzero jitter, whereas without jitter every task set with total
 utilization at most $\ln 2$ is schedulable and $\NP$-hardness is known for every utilization bound $c > \ln 2$. As a positive result, we show that the maximum jitter-to-period ratio $s = \max_i{\jitter{i}/\period{i}}< 1$ suffices to admit a bound similar to that of Liu and Layland. Every set
 of $n$ tasks with total utilization at most $(1-s)n(2^{1/n} - 1)$ is schedulable, which for $s = 0$ is exactly the Liu and Layland bound.
 The technical idea is to replace the jitter of each interfering task by a shorter period and thereby reduce the problem to the jitter-free case. Additionally,
 we show that this bound is tight for every $n \geq 2$ and every rational $s \in [0,1)$. In addition, we give a linear schedulability condition for each task that uses the individual jitter 
 ratios instead of their maximum. Utilization-based tests thus remain usable under release jitter once the jitter ratios are known.
\end{abstract}

\section{Introduction}
\label{sec:introduction}

\label{sec:intro-motivation}

Scheduling problems arise in both practice and theory.
Compared with the classical setting, real-time scheduling with jitter considers a delay before a job
can be processed. Control loops
in avionics, automotive electronics and industrial automation consist of tasks
that recur indefinitely and every job of such a task must complete before its
deadline. A single missed deadline may cause a system
failure~\cite{Buttazzo2011HardRealTime}. Timing behavior must therefore be
guaranteed before deployment by a schedulability analysis, which shows that the deadline
is met under all circumstances.
The common execution model on a single processor is fixed-priority
preemptive scheduling. Each task is assigned a static priority and at every
instant the processor executes the released job of highest priority. The model
is simple to implement, has little runtime overhead and is widely supported by
real-time operating systems~\cite{Buttazzo2011HardRealTime}. The question of how
to choose the priorities was settled for the classical setting by Liu and
Layland~\cite{Liu1973RMS}. They examine the Rate Monotonic Scheduling (\rms) model which assigns higher
priority to tasks with shorter periods. For implicit deadlines, \rms{} is optimal and a task
set is schedulable under \rms{} whenever its total utilization does not exceed
$n(2^{1/n}-1)$ which converges to $\ln 2 \approx 0.693$ as the number
of tasks $n$ grows.

The analysis is straightforward because every job is released the moment it
arrives and the worst case for every task is the simultaneous release of all
tasks at time zero, the so-called critical instant. In practice, this
assumption often fails since a job may have to wait due to a delay before it
becomes runnable. Some schedulers also release jobs
only at clock ticks. In all these cases the delay between
the arrival of a job and its release varies from job to job and is not known beforehand. Only an upper bound, the release jitter $\jitter{i}$ of the task, can be
guaranteed. In this paper we discuss whether the classical bound can also be used
for the jitter model and how the complexity of the problem behaves under jitter.

\subsection*{Related Work}
\label{sec:related-work}
Liu and Layland~\cite{Liu1973RMS} introduced the periodic task model with
implicit deadlines and proved the critical instant theorem. Furthermore, they established the
optimality of \rms{} among fixed-priority assignments and derived the
utilization bound $n(2^{1/n}-1)$. Serlin~\cite{Serlin1972TimeCritical} studied
the same setting independently at the same time. Lehoczky, Sha and
Ding~\cite{Lehoczky1989Hyperbolic} characterized \rms{} schedulability
exactly by comparing cumulative processor demand with available time at a
finite set of scheduling points. They also analyzed the average-case
behavior of the algorithm.
Lehoczky~\cite{Lehoczky1990Arbitrary} extended the analysis to deadlines larger
than periods. Bini, Buttazzo and
Buttazzo~\cite{Bini2003Hyperbolic} tightened the utilization test to the
hyperbolic bound $\prod_{i=1}^{n}(\util{i}+1) \le 2$, which dominates the
Liu--Layland condition while admitting linear running time.
Audsley, Burns, Richardson, Tindell and
Wellings~\cite{Audsley1993StaticPriority} presented an exact schedulability
analysis for static-priority preemptive systems that admits sporadic tasks,
blocking through shared resources and release jitter, and showed that it
subsumes the rate monotonic approach. For a schedulable task, the worst-case
time from release to completion is the least solution of a recurrence in
which each higher-priority task $\task{j}$
contributes $\lceil (w + \jitter{j})/\period{j} \rceil$ interfering jobs to a
window of length $w$. The jitter term accounts for a job that arrived before the
window opens but is released inside it. The recurrence is solved by a monotone
fixed-point iteration. Adding the jitter of the task gives its worst-case
response time measured from arrival. Our proofs build on this analysis.

Davis and Burns~\cite{DavisBurns2008Response} gave a linear-time sufficient
test for fixed-priority scheduling with release jitter. For preemptive
tasks without blocking, \cref{thm:linearJitter} relaxes their response-time
bound~\cite[Eq.~(26)]{DavisBurns2008Response} to use only utilizations and
jitter ratios in priority order. Their adaptation of the Liu--Layland
test~\cite[Eq.~(36)]{DavisBurns2008Response} orders tasks by $\deadline{i}-\jitter{i}$,
which can differ from \rms{} order. For implicit deadlines, increasing every
jitter allowance to $s\period{i}$, where $s=\max_j \jitter{j}/\period{j}$,
makes these orders agree and yields \cref{thm:jitter-elim-bound}.
\Cref{thm:jitter-elim-tight} shows that the resulting utilization bound
is tight for each task count $n\ge 2$ and rational $s\in[0,1)$.

Eisenbrand and Rothvo{\ss}~\cite{Eisenbrand2008NPhard} showed that computing the
worst-case response time of a task under rate monotonic preemptive scheduling
is $\NP$-hard and that the response time cannot be
approximated within any constant factor unless $\mathrm{P} = \NP$. Ekberg and
Yi~\cite{EkbergYi2017RMSNPhard} proved that fixed-priority schedulability of
sporadic tasks on one processor is weakly $\NP$-hard for implicit
deadlines with rate monotonic priorities. They showed the same for constrained
deadlines with deadline monotonic priorities, even if the utilization is bounded
by any constant $0 < c < 1$. The task sets in this reduction have implicit deadlines
for all tasks except the lowest-priority one which carries a constrained
deadline.
Ekberg~\cite{Ekberg2020NPhard} subsequently showed that for implicit deadlines
and rate monotonic priorities the problem is $\NP$-complete for every
utilization bound $c > \ln 2$. Therefore, $\ln 2$ is tight and separates the polynomially
decidable from the $\NP$-hard case. Deppert and Jansen~\cite{Deppert2023Duality} study fixed-priority response-time
analysis with constrained deadlines and release jitter
using integer programming. By dualizing the decision problem, they
reduce the computation of worst-case response times to instances of the \textsc{Mixing Set} problem. Furthermore,
they obtain a near-quadratic exact algorithm for harmonic periods and
show that smaller utilization leads to faster algorithms.

\subsection*{Contributions}
\label{sec:contributions}
Throughout, $\sigma_i := \jitter{i}/\period{i}$ denotes the jitter ratio of
task $\task{i}$ and $s := \lVert \sigma \rVert_\infty$ the largest jitter
ratio in the task set (\cref{def:jitter-ratio}).
We index tasks in nondecreasing order of their periods, breaking ties in
input order. For each task $\task{i}$, let $\hp{i}=\{1,\ldots,i-1\}$
denote the indices of all tasks with higher priority than $\task{i}$.

Our first result is negative. In the jitter-free setting, Liu and
Layland~\cite{Liu1973RMS} test schedulability from the single number
$\utiltotal$ whenever $\utiltotal \le n(2^{1/n}-1)$ and for harmonic periods
the bound rises to $1$ (\cref{thm:harmonic-bound}). Neither
statement has a counterpart under release jitter.
\begin{restatable}{theorem}{noharmonicboundjitter}
\label{thm:no-harmonic-bound-jitter}
For every $\varepsilon > 0$ there exists a two-task set $\taskset$ with
harmonic periods, implicit deadlines and the natural jitter constraint
$\jitter{i} \le \deadline{i} - \wcet{i}$, in which only the lowest-priority
task has jitter, with total utilization $\utiltotal < \varepsilon$, that is
not schedulable under \rms.
\end{restatable}
With jitter, even two tasks with harmonic periods can miss a deadline
at arbitrarily low total utilization.
Without jitter and with implicit deadlines, $\utiltotal\le\ln 2$ guarantees
schedulability under \rms. For every fixed utilization bound $c>\ln 2$,
deciding schedulability under $\utiltotal\le c$ is
$\NP$-hard~\cite{Ekberg2020NPhard}. A reduction from a problem of Ekberg and
Yi~\cite{EkbergYi2017RMSNPhard} shows that deciding \rms{} schedulability
under release jitter is $\NP$-hard
for every utilization bound $c>0$, even when the instance has at most one task with nonzero jitter.
\begin{restatable}[$\NP$-Hardness under Release Jitter]{theorem}{nphardjitter}
\label{thm:np-hard-jitter}
For every fixed constant $c>0$, deciding whether a set of sporadic tasks with
release jitter is schedulable under \rms{} on a single preemptive processor
is weakly $\NP$-hard, even when restricted to task sets that
\begin{enumerate}
\item have implicit deadlines ($\deadline{i} = \period{i}$), positive integer
      execution times and periods ($\wcet{i},\period{i} \ge 1$) and nonnegative
      integer release jitters satisfying $0 \le \jitter{i} \le \period{i}-\wcet{i}$,
\item have total utilization $\utiltotal \le c$ and
\item contain at most one task with nonzero release jitter.
\end{enumerate}
\end{restatable}
\vspace{\topsep}
The main result of the paper is a tight bound on the total utilization that depends only on $n$ and $s$. \Cref{thm:jitter-elim-bound} shows that every task set with total utilization at most this bound is schedulable and \cref{thm:jitter-elim-tight} shows that the bound is tight for any $n \ge 2$ and any rational $s \in [0,1)$. We begin with a simpler sufficient test, which is a linear condition for each task.
\begin{restatable}{theorem}{linearJitter}\label{thm:linearJitter}
  Let $\taskset$ be a sporadic task set with implicit deadlines, integer parameters and the natural jitter constraint $\jitter{i} \le \period{i} - \wcet{i}$. Under \rms{}, task $\task{i}$ is schedulable if
  \begin{equation}\label{eq:linear-per-task}
    \util{i} + \sum_{j \in \hp{i}} (2 - \sigma_i + \sigma_j)\,\util{j} \le 1 - \sigma_i .
  \end{equation}
\end{restatable}
Taking the worst case over all tasks gives the bound $\utiltotal \le (1-s)/(2+s)$ (\cref{cor:jitter-util-bound}), which only depends on $\utiltotal$ and $s$. At $s = 0$ it evaluates to $\frac12$ and therefore falls short of the Liu--Layland bound $n(2^{1/n}-1) \ge \ln 2$. Our second bound closes this gap.
\begin{restatable}[Jitter-Eliminated Utilization Bound]{theorem}{jitterelimbound}\label{thm:jitter-elim-bound}
Let $\taskset$ be a sporadic task set with implicit deadlines, integer parameters and the natural jitter constraint $\jitter{i} \le \period{i} - \wcet{i}$, and let $s = \lVert \sigma \rVert_\infty < 1$. Then $\taskset$ is schedulable under \rms{} if
\begin{equation}\label{eq:jitter-elim-bound}
\utiltotal \le (1 - s) n\left(2^{1/n} - 1\right).
\end{equation}
\end{restatable}
At $s = 0$ this is exactly the Liu--Layland bound, so the classical result is
recovered as the jitter-free special case. Furthermore, the bound is tight for every $n \ge 2$ and every
rational $s$.
\begin{restatable}{theorem}{jitterelimtight}\label{thm:jitter-elim-tight}
For every integer $n \ge 2$, every rational $s \in [0,1)$ and every $\varepsilon > 0$ there exists a set of $n$ sporadic tasks with implicit deadlines, integer parameters, the natural jitter constraint $\jitter{i} \le \period{i} - \wcet{i}$ and $\lVert \sigma \rVert_\infty = s$ whose total utilization is less than $(1-s)\,n\left(2^{1/n}-1\right) + \varepsilon$ but which is not schedulable under \rms.
\end{restatable}

\section{Preliminaries}
\label{sec:preliminaries}

We consider a uniprocessor real-time system executing a finite set of $n$ sporadic tasks $\taskset = \{ \task{1}, \ldots, \task{n} \}$. Following the sporadic task model of Deppert and Jansen \cite{Deppert2023Duality}, which generalizes the classical periodic model of Liu and Layland \cite{Liu1973RMS} we get the following definition.
\begin{definition}[Task parameters]
\label{def:task-parameters}
A task $\task{i}$ is a tuple $(\wcet{i},\deadline{i},\period{i},\jitter{i})$.
\begin{itemize}
  \item $\wcet{i}\ge1$ is the worst-case execution time (WCET) of a single job.
  \item $\deadline{i}$ is the time from arrival to the absolute deadline.
  \item $\period{i}$ is the minimum time between two consecutive arrivals.
  \item $\jitter{i}\ge0$ is the maximum delay from arrival to release.
        A job becomes eligible for execution at its release.
\end{itemize}
\end{definition}
\vspace{\topsep}
We assume throughout that all task parameters are integers, that $\wcet{i} \leq \deadline{i} \leq \period{i}$ (constrained deadlines) and that $\jitter{i} \leq \deadline{i} - \wcet{i}$, which we call the natural jitter constraint. Task $\task{i}$ generates an infinite sequence of jobs. The $k$-th job arrives at time $a_k$ with $a_{k+1} - a_k \geq \period{i}$, is released at time $a_k + j_k$ where $0 \leq j_k \leq \jitter{i}$ and has absolute deadline $a_k + \deadline{i}$. The actual jitter value $j_k$ is not known beforehand and only the upper bound $\jitter{i}$ is fixed. When $\deadline{i} = \period{i}$ for all tasks $\task{i}$ the corresponding instance has implicit deadlines.

\begin{definition}[Utilization]
\label{def:utilization}
The utilization of $\task{i}$ is $\util{i} = \wcet{i} / \period{i}$. The total utilization of $\taskset$ is
\[
  \utiltotal = \sum_{i=1}^{n} \util{i} = \sum_{i=1}^{n} \frac{\wcet{i}}{\period{i}}.
\]
\end{definition}
If the utilization exceeds $1$, the instance is not schedulable, since over a long enough interval the demand for processing time exceeds the processor's capacity. Therefore, any schedulable instance has $\utiltotal \leq 1$. This definition is not to be confused with an instance fully utilizing the processor, which is the case if increasing the execution time of any task would cause the instance to become unschedulable.
We will later also need the following definition, which measures how large the jitter of a task is compared to its period.

\begin{definition}[Jitter ratio]
\label{def:jitter-ratio}
Let the jitter ratio of $\task{i}$ be $\sigma_i := \jitter{i} / \period{i}$ and let $\sigma := (\sigma_1, \ldots, \sigma_n)$. The maximum jitter ratio of $\taskset$ is
\[
  s = \lVert \sigma \rVert_\infty = \max_{1 \le i \le n} \sigma_i.
\]
\end{definition}
Since $\jitter{i} \le \deadline{i} - \wcet{i} \le \period{i} - \wcet{i}$, every jitter ratio satisfies $\sigma_i \le 1 - \util{i} < 1$ and $s \in [0, 1)$ follows. A task set is jitter-free if and only if $s = 0$.

Under preemptive rate-monotonic scheduling (\rms), shorter periods give
higher priority. We retain the indexing from the introduction, with
$\period{1}\le\cdots\le\period{n}$. The input order breaks ties and remains
fixed throughout. Whenever a job is ready, the processor executes a ready
job of highest priority. Jobs of the same task execute in order of arrival.

We call a task $\task{i}$ schedulable if every job of $\task{i}$ completes by its absolute deadline, for every possible arrival sequence and all possible combinations of jitter of all tasks. A task set $\taskset$ is schedulable if all of its tasks are schedulable.
To decide whether a task set $\taskset$ is schedulable, it suffices to check whether every task is schedulable in the worst case, called the critical instant. For the jitter-free case, Liu and Layland \cite{Liu1973RMS} established that the critical instant for $\task{i}$ occurs when every task $\task{j}$ with higher priority releases a job at the same time as $\task{i}$ and all tasks release their jobs as early as possible, i.e., every $\period{j}$ time units.
Building on this critical instant, Liu and Layland derive a closed-form sufficient condition for schedulability under \rms.

\begin{theorem}[Utilization Bound, {\cite[Theorem~5]{Liu1973RMS}}]
\label{thm:utilization-bound}
Let $\taskset = \{\task{1}, \ldots, \task{n}\}$ be a jitter-free task set with implicit deadlines, scheduled under \rms. If
\begin{equation}
  \label{eq:utilization-bound}
  \utiltotal \leq n\!\left(2^{1/n} - 1\right),
\end{equation}
then $\taskset$ is schedulable. Moreover, the bound $n(2^{1/n}-1)$ is tight.
\end{theorem}
The bound is tight but only sufficient. It decreases in $n$ towards $\ln 2 \approx 0.693$, so every jitter-free task set with implicit deadlines and $\utiltotal \le \ln 2$ is schedulable, while deciding \rms{} schedulability of such task sets is $\NP$-hard even if the utilization is bounded by any constant $c > \ln 2$~\cite{Ekberg2020NPhard}. For harmonic periods, the bound rises to $1$~\cite{KuoMok1991Harmonic}.

\begin{definition}[Harmonic periods]
\label{def:harmonic}
A task set $\taskset$ has \emph{harmonic periods} if $\period{j} / \period{i} \in \mathbb{Z}_{\ge 1}$ for all $1 \le i \le j \le n$, i.e., every period divides all longer ones.
\end{definition}

\begin{theorem}[Harmonic Utilization Bound]
\label{thm:harmonic-bound}
  Let $\taskset$ be a jitter-free task set with
  implicit deadlines ($\deadline{i} = \period{i}$) and harmonic periods,
  scheduled under \rms.  Then $\taskset$ is schedulable if and only if
  \[
    \utiltotal \le 1.
  \]
\end{theorem}
The sufficiency direction is due to Kuo and Mok~\cite{KuoMok1991Harmonic}, who showed that for harmonic task sets (called ``simply periodic'' there) the utilization bound of \cref{thm:utilization-bound} increases to $1$, independently of the number of tasks. The other direction is already given by \cref{def:utilization}.
With release jitter, the jitter-free critical instant is no longer the worst case, since a higher-priority job that arrived earlier can be delayed by its jitter until it is released together with the job of $\task{i}$.

\begin{theorem}[Critical instant with jitter, {\cite{Audsley1993StaticPriority}}]
\label{thm:critical-instant-jitter}
A critical instant for $\task{i}$ occurs when a job of $\task{i}$ arrives at time $-\jitter{i}$ and is released at time $0$, and every task $\task{j}$ with $j \in \hp{i}$ has a job that arrives at time $-\jitter{j}$ and is released at time $0$, followed by jobs that arrive every $\period{j}$ time units and are released without jitter, i.e., at times $q\period{j} - \jitter{j}$ for $q \geq 1$.
\end{theorem}
In the critical instant of \cref{thm:critical-instant-jitter}, the job of $\task{i}$ is released at time $0$ and has its deadline at $L_i := \deadline{i} - \jitter{i}$, which we call the \emph{effective deadline} of $\task{i}$. A task $\task{j}$ with $j \in \hp{i}$ releases its jobs at time $0$ and at times $q\period{j} - \jitter{j}$ for $q \ge 1$, so exactly $\lceil (t + \jitter{j})/\period{j} \rceil$ of them are released in $[0, t)$. The work released in $[0, t)$ by $\task{i}$ and its higher-priority tasks is therefore
\begin{equation}
  \label{eq:demand}
  g_i(t) = \wcet{i} + \sum_{j \in \hp{i}} \left\lceil \frac{t + \jitter{j}}{\period{j}} \right\rceil \wcet{j}, \qquad t > 0,
\end{equation}
and the job of $\task{i}$ completes at the first time $t$ at which the processor has finished all of it. This is the response-time analysis of Audsley et al.~\cite{Audsley1993StaticPriority}.

\begin{theorem}[Response-time analysis with jitter, {\cite{Audsley1993StaticPriority}}]
\label{thm:rta-jitter}
Let $w_i$ be the smallest solution of $t = g_i(t)$, or $w_i = \infty$ if none exists. Task $\task{i}$ is schedulable if and only if $w_i \le L_i$. In that case, $w_i$, which we call the \emph{busy window} of $\task{i}$, is the worst-case time from the release of a job of $\task{i}$ to its completion and $\rt{i} = \jitter{i} + w_i$ is its worst-case response time.
\end{theorem}
Computing $w_i$ requires iterating $g_i$, which can take pseudo-polynomially many steps.
The sufficient tests in \cref{sec:jitter-ratio-bounds} only need to establish
that some $t\in(0,L_i]$ satisfies $g_i(t)\le t$. The following lemma is the
jitter analogue of the time-demand analysis of Lehoczky et al.~\cite{Lehoczky1989Hyperbolic}.

\begin{lemma}
\label{lem:fixpoint}
Task $\task{i}$ is schedulable if and only if $g_i(t) \le t$ for some $t \in (0, L_i]$. In this case, $w_i \le t$.
\end{lemma}

\begin{figure}[!ht]
  \centering
  \begin{tikzpicture}[x=0.098\textwidth,y=0.57cm,>=stealth,font=\small]
  \draw[->] (0,0) -- (7.55,0) node[right] {$w$};
  \draw[->] (0,0) -- (0,6.6) node[above] {$y$};
  \draw[gray] (0,0) -- (6.25,6.25) node[right,black] {$y=w$};
  \draw[thick] (0,3)--(2,3) (2,4)--(3,4) (3,5)--(7,5)
     node[right] {$g_3(w)$};
  \foreach \x/\y in {0/3,2/4,3/5}
    \draw[fill=white] (\x,\y) circle (1.35pt);
  \foreach \x/\y in {2/3,3/4,7/5}
    \fill (\x,\y) circle (1.35pt);
  \foreach \x in {5,5.5} \draw[gray,dotted] (\x,0)--(\x,5);
  \foreach \x/\y/\u/\v in {1/0/1/3,1/3/3/3,3/3/3/4,3/4/4/4,4/4/4/5,4/5/5/5}
    \draw[->,orange!75!black,thick] (\x,\y)--(\u,\v);
  \draw[|-|] (5.5,5)--(5.5,5.5) node[midway,right,xshift=2pt,yshift=2pt] {$g_3(t)\le t$};
  \foreach \x/\lab in {0/0,1/1,2/2,3/3,4/4,5/{w_3},5.5/t,6/{L_3}}
    \draw (\x,0.12)--(\x,-0.12) node[below] {$\lab$};
  \foreach \y in {3,4,5}
    \node[left] at (-0.08,\y) {$\y$};
\end{tikzpicture}
  \caption{Fixed-point iteration for $\task{3}$ with tasks $(1,5,5,3)$,
  $(1,6,6,3)$ and $(1,7,7,1)$.
  For $t=5.5$ it holds $g_3(t)=5\le t\le L_3=6$.}
  \label{fig:fixpoint-condition}
\end{figure}
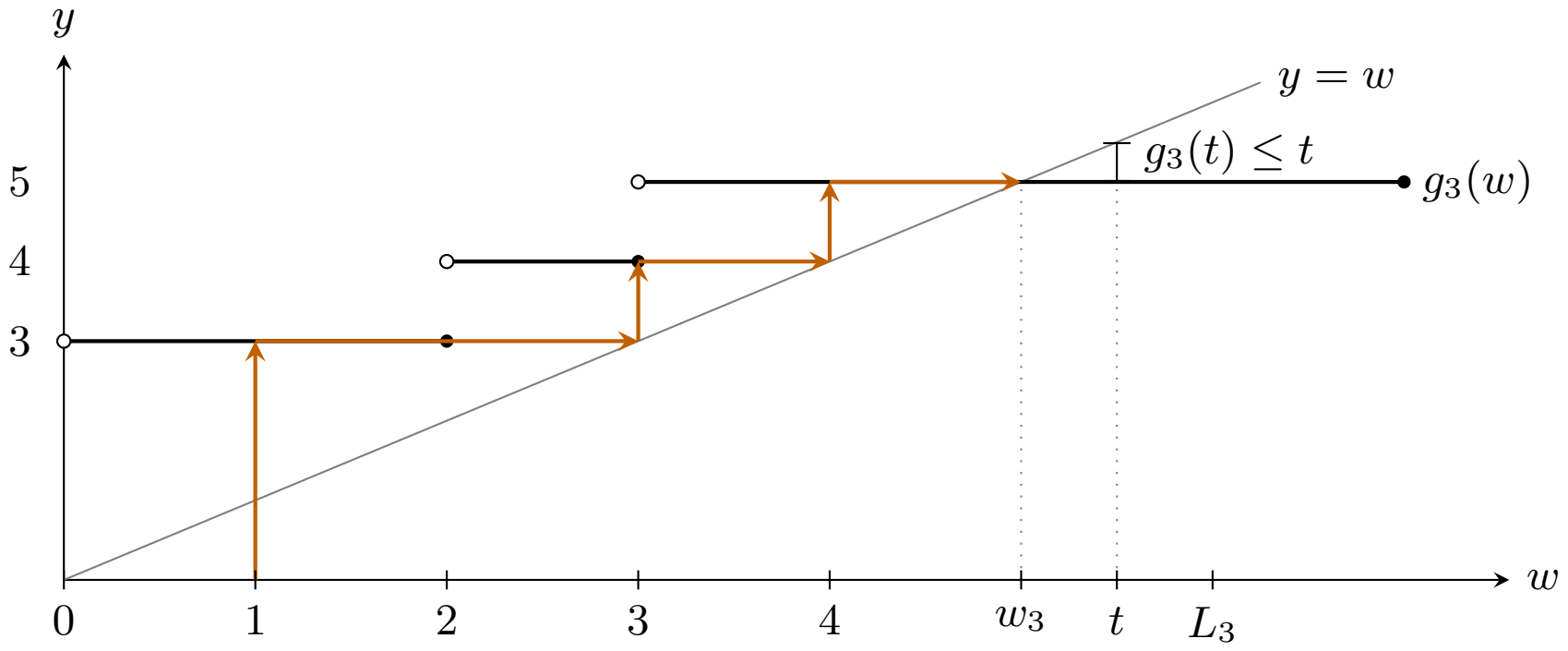

\begin{proof}
If $\task{i}$ is schedulable, then $w_i \le L_i$ by \cref{thm:rta-jitter} and $t = w_i \ge \wcet{i} > 0$ satisfies $g_i(t) = t$. Let $t \in (0, L_i]$ with $g_i(t) \le t$. Every ceiling in \eqref{eq:demand} is non-decreasing, so $g_i$ is non-decreasing. Now consider the iteration $w^{(0)} = \wcet{i}$ and $w^{(k+1)} = g_i(w^{(k)})$, illustrated in \cref{fig:fixpoint-condition}. By induction, $w^{(k)} \le t$ for all $k$: For $k = 0$ we have $w^{(0)} = \wcet{i} \le g_i(t) \le t$ and $w^{(k)} \le t$ implies $w^{(k+1)} = g_i(w^{(k)}) \le g_i(t) \le t$. The sequence is also non-decreasing, since $w^{(1)} = g_i(\wcet{i}) \ge \wcet{i} = w^{(0)}$ and $g_i$ is non-decreasing. Since $g_i$ has only finitely many steps up to $t$, the sequence eventually reaches a fixpoint $w^* \le t$ of $g_i$. Thus $w_i \le w^* \le t \le L_i$ and $\task{i}$ is schedulable by \cref{thm:rta-jitter}.
\end{proof}

\section{No Utilization-only Bound}
\label{sec:no-utilization-only-bound}
In this section we show that no utilization bound survives release jitter, not
even for harmonic periods (\cref{sec:no-util-bound-jitter}), and that the
decision problem is $\NP$-hard under every positive utilization bound
(\cref{sec:complexity-jitter}).

\subsection{No Utilization Bound under Jitter}
\label{sec:no-util-bound-jitter}

The utilization bound $n(2^{1/n}-1)$ of Liu and Layland holds for task sets
with implicit deadlines and, for harmonic periods (\cref{def:harmonic}), it
rises to $1$ (\cref{thm:harmonic-bound}). We now show that neither bound
extends to the jitter setting. No positive constant provides a sufficient
schedulability condition based on utilization alone, even when all periods
are harmonic and only a single task has jitter.

\noharmonicboundjitter*

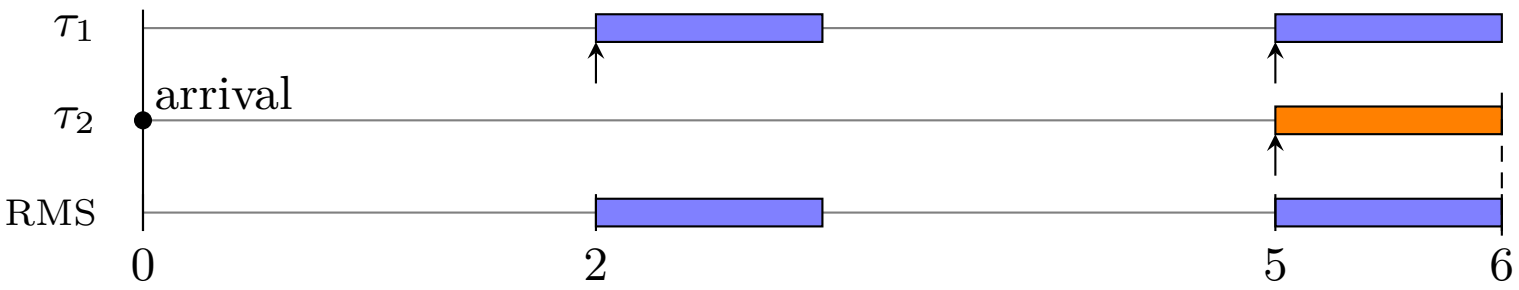
\begin{figure}[!ht]
  \centering
  \begin{tikzpicture}[schedule, x=0.107\textwidth, font=\small]
  \schedrow{0}{6}{$\task{1}$};
  \schedrow{-1}{6}{$\task{2}$};
  \schedrow{-2}{6}{\scriptsize\rms};
  \draw (0,0.2) -- (0,-2.2);
  \foreach \x in {2,5}{
    \schedjob{0}{\x}{\x+1}{blue!50};
    \schedrelease{0}{\x};
    \schedjob{-2}{\x}{\x+1}{blue!50};
  }
  \schedjob{-1}{5}{6}{orange};
  \schedrelease{-1}{5};
  \fill (0,-1) circle (1.7pt);
  \node[above right,inner sep=2pt] at (0,-1) {arrival};
  \draw[densely dashed] (6,-0.7)--(6,-2.25);
  \foreach \x in {0,2,5,6} \schedtick{-2}{\x}{$\x$};
\end{tikzpicture}
  \caption{Visualization of the task set ruling out a harmonic bound, here $N = 3$.}
  \label{fig:harmonic_util_bound}
\end{figure}

\begin{proof}
  Choose an integer $N\ge2$ with $N>3/(2\varepsilon)$ and define
  \begin{align*}
    \task{1} &= (\wcet{1}, \deadline{1}, \period{1}, \jitter{1})
              = (1, N, N, 0), \\
    \task{2} &= (\wcet{2}, \deadline{2}, \period{2}, \jitter{2})
              = (1, 2N, 2N, 2N - 1).
  \end{align*}
  The periods are harmonic, $\period{2}/\period{1} = 2 \in \mathbb{Z}_{\ge 1}$, both deadlines are implicit and only $\task{2}$ has jitter. The natural jitter constraint holds with equality for $\task{2}$: $\jitter{2} = 2N - 1 = \deadline{2} - \wcet{2}$. Since $\period{1} < \period{2}$, \rms{} gives $\task{1}$ higher priority. The total utilization is
  \[
    \utiltotal = \frac{1}{N} + \frac{1}{2N} = \frac{3}{2N}
      \xrightarrow{N \to \infty} 0,
  \]
  so $\utiltotal<\varepsilon$. Consider the releases in \cref{fig:harmonic_util_bound}.
  A job of $\task{2}$ arrives at $0$ and is released at $2N-1$. Its absolute
  deadline is $2N$. Two jobs of $\task{1}$ arrive at $N-1$ and $2N-1$ and
  are released immediately. At $2N-1$ both tasks release a job. The processor
  selects $\task{1}$ and executes it throughout $[2N-1,2N)$. The job of
  $\task{2}$ receives no execution before its deadline.
\end{proof}

\subsection{Computational Complexity}
\label{sec:complexity-jitter}

\Cref{thm:no-harmonic-bound-jitter} shows that no utilization bound guarantees schedulability under \rms{} once release jitter is introduced. We now show that deciding schedulability under \rms{} is in fact $\NP$-hard for every utilization bound $c > 0$. We first fix the decision problem and show that it lies in $\NP$, so that the hardness result yields $\NP$-completeness.

\begin{definition}[\textrm{\textsc{Jitter-RMS-Scheduling}}]
\label{def:jitter-rms-scheduling}
Given positive integers $\wcet{i}, \period{i}$ and non-negative integers $\jitter{i}$ for $i = 1, \ldots, n$, encoded in binary, with $\period{1} \le \cdots \le \period{n}$ and $\jitter{i} \le \period{i} - \wcet{i}$, decide whether the task set $\{\task{1}, \ldots, \task{n}\}$ with $\task{i} = (\wcet{i}, \period{i}, \period{i}, \jitter{i})$ is schedulable under \rms. The input order breaks ties between equal periods.
\end{definition}
Since all deadlines are implicit, the effective deadline of $\task{i}$ is $L_i = \period{i} - \jitter{i}$. For $t > 0$ every ceiling in \eqref{eq:demand} is a positive integer, so $g_i(t)$ is an integer with $g_i(t) \ge \wcet{i}$. In particular, the busy window $w_i$ of \cref{thm:rta-jitter} is a solution of $t = g_i(t)$ and therefore an integer with $w_i \ge \wcet{i}$ whenever it is finite.

\begin{proposition}
\label{prop:in-np}
\textup{\textsc{Jitter-RMS-Scheduling}} is in $\NP$.
\end{proposition}

\begin{proof}
A certificate is a vector $(t_1, \ldots, t_n)$ of integers with $\wcet{i} \le t_i \le L_i$ and $g_i(t_i) \le t_i$ for all $i \in \{1, \ldots, n\}$. It consists of $n$ integers, each at most $\max_i \period{i}$, so its length is polynomial in the input size. It is verified by $n$ evaluations of $g_i$, each a sum of at most $n$ ceilings of numbers of polynomial bit length, hence in polynomial time.
If such a vector exists, then for every $i$ the point $t_i \in (0, L_i]$ satisfies $g_i(t_i) \le t_i$, so $\task{i}$ is schedulable by \cref{lem:fixpoint}. Conversely, if the instance is schedulable, then $w_i \le L_i$ for every $i$ by \cref{thm:rta-jitter}, and $w_i = g_i(w_i)$ is an integer with $w_i \ge \wcet{i}$. Hence $(w_1, \ldots, w_n)$ is a certificate.
\end{proof}
We reduce from the constrained-deadline problem of Ekberg and
Yi~\cite{EkbergYi2017RMSNPhard}. On the task sets they construct, the rate-monotonic and
deadline-monotonic priority orders are the same~\cite[proof of Lemma~II.6]{EkbergYi2017RMSNPhard}.
Ekberg~\cite[Theorem~II.3 and footnote~3]{Ekberg2020NPhard} gives the
following formulation.

\begin{figure}[!ht]
  \centering
  \begin{tikzpicture}[schedule,x=0.107\textwidth,font=\small]
  \schedrow{0}{6}{$\task{n}$};
  \schedrow{-2.45}{6}{$\task{n}'$};
  \draw (0,0.2)--(0,-2.65) node[below left,inner sep=2pt] {$0$};
  \schedjob{0}{0}{3}{blue!45};
  \schedrelease{0}{0};
  \schedtick{0}{4}{$D_n=4$};
  \schedtick{0}{6}{$T_n=6$};
  \schedinterval{0}{0}{3}{$w_n=3$};
  \schedjob{-2.45}{2}{5}{blue!45};
  \schedrelease{-2.45}{2};
  \schedinterval{-2.45}{0}{2}{$J_n'=2$};
  \schedinterval{-2.45}{2}{5}{$w_n'=3$};
  \schedtick{-2.45}{6}{$T_n'=6$};
\end{tikzpicture}
  \caption{Replacing $\deadline{n}=4$ by an implicit deadline $\period{n}=6$
  and jitter $\jitter{n}'=2$. Each blue bar shows the entire window from
  release to completion, including interference. Both windows have length $3$.}
  \label{fig:jitter-reduction}
\end{figure}
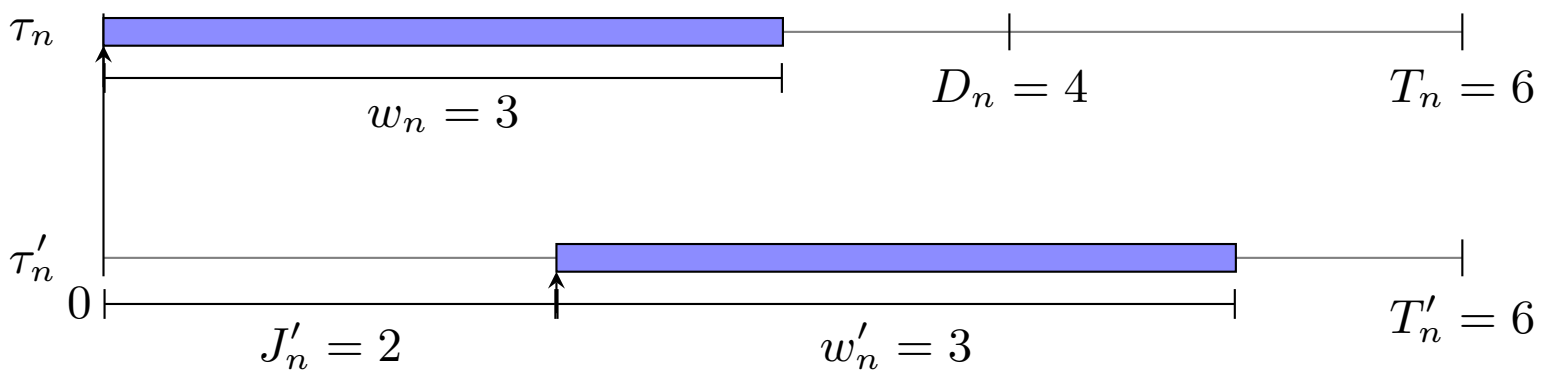

\begin{theorem}[Ekberg and Yi~\cite{EkbergYi2017RMSNPhard}, as stated in {\cite[Theorem~II.3]{Ekberg2020NPhard}}]\label{thm:reductionSource}
For every fixed $c>0$, deciding fixed-priority schedulability of jitter-free
sporadic or synchronous periodic tasks on one preemptive processor is
weakly $\NP$-hard even if
    \begin{itemize}
        \item total utilization is at most $c$,
        \item priorities follow \rms{} order,
        \item all higher-priority tasks have implicit deadlines and
        \item the lowest-priority task has a constrained deadline.
    \end{itemize}
\end{theorem}
\vspace{\topsep}
We now show that we can give a similar reduction when considering our jitter model. 
The idea is to reduce from \Cref{thm:reductionSource}. 
\Cref{fig:jitter-reduction} shows the idea of the construction. The top shows a job of the source task
$\task{n}$ released at arrival with a constrained deadline
$\deadline{n}\le\period{n}$. The bottom row shows the corresponding job of
$\task{n}'$ with implicit deadline $\period{n}$ and jitter
$\jitter{n}'=\period{n}-\deadline{n}$. The jitter delays the release to $\jitter{n}'$, so the span from release to the
implicit deadline equals $\period{n} - \jitter{n}' = \deadline{n}$ again. Since
the higher-priority tasks are jitter-free, the busy window $w_n$ is unchanged.
The whole picture is shifted right by $\jitter{n}'$. Hence, $\task{n}'$ meets
its deadline if and only if $\task{n}$ does.
\nphardjitter*
\vspace{\topsep}

\begin{proof}
  Fix $c>0$ and choose a rational $0<c_0<\min\{c,1\}$. Let
  $\mathcal{T}_{\mathrm{in}}$ be a sporadic task set from \cref{thm:reductionSource}
  with utilization at most $c_0$. Thus $\wcet{i}\le\period{i}=\deadline{i}$
  for $i<n$. If $\wcet{n}>\deadline{n}$, the source instance is unschedulable.
  We then output the unschedulable fixed two-task instance from
  \cref{thm:no-harmonic-bound-jitter} with $\varepsilon=c_0$.
  Otherwise $\wcet{n}\le\deadline{n}\le\period{n}$ and we construct
  $\mathcal{T}_{\mathrm{out}} = \{\task{1}', \ldots, \task{n}'\}$ by setting
  \[
    \task{i}' =
    \begin{cases}
      (\wcet{i}, \period{i}, \period{i}, 0),
        & 1 \le i \le n-1, \\[4pt]
      (\wcet{n}, \period{n}, \period{n}, \period{n} - \deadline{n}),
        & i = n.
    \end{cases}
  \]
  Periods and execution times stay the same and every higher-priority
task gets jitter 0. Only the lowest-priority task,
which previously had the constrained deadline, receives jitter.
  All deadlines are implicit and all parameters are integers. The natural
  jitter constraint holds because
  \[
    \jitter{i}'=0\le\period{i}'-\wcet{i}' \quad(i<n),\qquad
    0\le\jitter{n}'=\period{n}-\deadline{n}\le\period{n}'-\wcet{n}'.
  \]
  Thus at most one task has nonzero jitter. Execution times and periods are
  unchanged, so $\utiltotal(\mathcal{T}_{\mathrm{out}})
  =\utiltotal(\mathcal{T}_{\mathrm{in}})\le c_0<c$.
  For $i<n$, the tasks of priority at least that of $\task{i}$ are unchanged.
  Hence $g'_i=g_i$ and $L'_i=L_i$. For the lowest-priority task, the demand
  depends on its own execution time and the higher-priority tasks only. Thus
  \[
    g'_n(t)=\wcet{n}+\sum_{j<n}\left\lceil t/\period{j}\right\rceil\wcet{j}
           =g_n(t),\qquad
    L'_n=\period{n}-\jitter{n}'=\deadline{n}=L_n.
  \]
  By \cref{lem:fixpoint}, each task has exactly the same witnesses in both
  instances. The reduction preserves schedulability and runs in polynomial time.
  This proves $\NP$-hardness by \cref{thm:reductionSource}.
\end{proof}
Hence, $\NP$-hardness holds for every $c > 0$ once a single task may have release jitter, whereas the jitter-free result of Ekberg~\cite{Ekberg2020NPhard} covers every $c > \ln 2$. Furthermore, we can conclude that our problem is (weakly) $\NP$-complete.
\begin{corollary}
\label{cor:weakly-np-complete}
\textup{\textsc{Jitter-RMS-Scheduling}} is $\NP$-complete. It remains $\NP$-complete when restricted, for any fixed rational $c > 0$, to instances with $\utiltotal \le c$ and at most one task with $\jitter{i} > 0$. It is decidable in pseudo-polynomial time, so it is weakly $\NP$-complete.
\end{corollary}
\begin{proof}
    $\NP$-completeness follows from \Cref{prop:in-np} and \Cref{thm:np-hard-jitter}. It remains to give a pseudo-polynomial algorithm. By the proof of \cref{prop:in-np}, $\task{i}$ is schedulable if and only if $g_i(t) \le t$ for some integer $t$ with $\wcet{i} \le t \le L_i$. There are at most $\period{i}$ such $t$ and each is tested with one evaluation of $g_i$, so all $n$ tasks are tested with at most $n \cdot \max_i \period{i}$ evaluations of $g_i$. Each is a sum of at most $n$ ceilings of numbers of polynomial bit length. The running time is therefore polynomial in $n$ and $\max_i \period{i}$.
\end{proof}

\section{Jitter Ratio Based Bounds}
\label{sec:jitter-ratio-bounds}

\Cref{sec:no-utilization-only-bound} shows that no bound with utilization alone exists under release jitter. In the counterexample of \cref{thm:no-harmonic-bound-jitter}, the jitter of the lowest-priority task shrinks the effective deadline $L_2 = \period{2} - \jitter{2}$ to a single time unit, no matter how small the utilization is. Under implicit deadlines, the effective deadline is $L_i = (1-\sigma_i)\,\period{i}$, so what matters is the jitter relative to the period, and we derive bounds in terms of $\utiltotal$ and the maximum jitter ratio $s$.

Both proofs use \cref{lem:fixpoint}: To show that a task is schedulable, it suffices to find a single $t \in (0, L_i]$ with $g_i(t) \le t$ instead of computing its busy window $w_i$. The first bound uses $t = L_i$ and linearizes the ceilings in $g_i(L_i)$. For the second bound, we replace the jitter of each higher-priority task by a shorter period. This allows us to reuse the Liu--Layland bound to find a suitable value for $t$.

\subsection{A First Bound}\label{sec:jitter-util-bound}

Throughout this section we assume implicit deadlines and write $\util{\hp{i}} = \sum_{j \in \hp{i}} \util{j}$ for the utilization of the higher-priority tasks. Evaluating the demand function \eqref{eq:demand} at $t = L_i$ separates the jitter of the higher-priority tasks from their regular interference, since jitter causes at most one extra interfering job per higher-priority task.

\begin{theorem}[Discrete Jitter-Aware Schedulability Test]
\label{thm:discrete-jitter-test}
  Let $\taskset = \{\task{1}, \ldots, \task{n}\}$ be a sporadic task set with release jitter, implicit deadlines, integer parameters and the natural jitter constraint $\jitter{i} \le \period{i} - \wcet{i}$, scheduled under \rms.  If for every $i \in \{1, \ldots, n\}$
  \begin{equation}
    \label{eq:discrete-test}
    \wcet{i} + \sum_{j \in \hp{i}} \left\lceil \frac{L_i}{\period{j}} \right\rceil \wcet{j} + \sum_{\substack{j \in \hp{i} \\ \jitter{j} > 0}} \wcet{j} \le L_i
  \end{equation}
  where $L_i = \period{i} - \jitter{i}$ is the effective deadline of $\task{i}$, then $\taskset$ is schedulable under \rms.
\end{theorem}

\begin{proof}
  Let $\task{i}$ be any task and let $g_i$ be its demand function~\eqref{eq:demand}. The natural jitter constraint gives $L_i = \period{i} - \jitter{i} \ge \wcet{i} > 0$, so by \cref{lem:fixpoint} it suffices to show $g_i(L_i) \le L_i$.  We evaluate $g_i$ at $L_i$ and bound each interference term $\lceil (L_i + \jitter{j})/\period{j} \rceil$ according to whether $\task{j}$ has jitter.
  If $\jitter{j} = 0$, the term is simply $\lceil L_i/\period{j} \rceil$. If $\jitter{j} > 0$, the natural constraint gives
      $0 < \jitter{j} \le \period{j} - \wcet{j} < \period{j}$, so
      $\lceil \jitter{j}/\period{j} \rceil = 1$.  Subadditivity of the ceiling then gives
      \[
        \left\lceil \frac{L_i + \jitter{j}}{\period{j}} \right\rceil
          \le \left\lceil \frac{L_i}{\period{j}} \right\rceil
          + \left\lceil \frac{\jitter{j}}{\period{j}} \right\rceil
          = \left\lceil \frac{L_i}{\period{j}} \right\rceil + 1 .
      \]
  Without jitter, the interference term is $\lceil L_i/\period{j}\rceil\wcet{j}$.
  Positive jitter can add at most one job of cost $\wcet{j}$.
  Summing the upper bounds gives
  \[
    g_i(L_i)
      \le \wcet{i}
      + \sum_{j \in \hp{i}} \left\lceil \frac{L_i}{\period{j}} \right\rceil \wcet{j}
      + \sum_{\substack{j \in \hp{i} \\ \jitter{j} > 0}} \wcet{j} .
  \]
  By the hypothesis \eqref{eq:discrete-test}, the right-hand side is $\le L_i$, hence
  $g_i(L_i) \le L_i$ and $\task{i}$ is schedulable by \cref{lem:fixpoint}. Since this holds for every $i$, the whole task set $\taskset$ is schedulable.
\end{proof}
Equation \eqref{eq:discrete-test} shows how added jitter makes scheduling a task set harder: The jitter of $\task{i}$ itself shortens its window from $\period{i}$ to $L_i = \period{i} - \jitter{i}$, and each higher-priority task with jitter can add another job of interference. Even without jitter this test is only sufficient, since it checks the demand function only at $t = \period{i}$.
By linearizing the ceilings in $g_i(L_i)$, we obtain a condition for each task in terms of utilization and jitter ratios.

\linearJitter*
\begin{proof}
  By \cref{lem:fixpoint} it suffices to show $g_i(L_i) \le L_i$. We divide $g_i(L_i)$ by $\period{i}$ and apply $\lceil x \rceil \le x + 1$ to every interference term. This gives the first line of
  \begin{align*}
    \frac{g_i(L_i)}{\period{i}}
      &\le \util{i} + \sum_{j \in \hp{i}} \left( \frac{L_i + \jitter{j}}{\period{j}} + 1 \right) \frac{\wcet{j}}{\period{i}} \\
      &= \util{i} + \sum_{j \in \hp{i}} \left( (1 - \sigma_i)\,\util{j} + (1 + \sigma_j)\,\frac{\wcet{j}}{\period{i}} \right) \\
      &\le \util{i} + \sum_{j \in \hp{i}} (2 - \sigma_i + \sigma_j)\,\util{j},
  \end{align*}
  where the equality uses $\frac{L_i}{\period{j}} \cdot \frac{\wcet{j}}{\period{i}} = (1 - \sigma_i)\,\util{j}$. The last step uses $\wcet{j}/\period{i} \le \wcet{j}/\period{j} = \util{j}$, as $\period{j} \le \period{i}$. The right-hand side is at most $1 - \sigma_i$ by \eqref{eq:linear-per-task}.
\end{proof}
Taking the worst case over all tasks gives a single inequality that only contains $\utiltotal$ and $s = \lVert \sigma \rVert_\infty$.
Note that this weakens the condition of \Cref{thm:linearJitter}.
\begin{corollary}
\label{cor:jitter-util-bound}
Let $\taskset$ be a sporadic task set with implicit deadlines, integer parameters and the natural jitter constraint $\jitter{i} \le \period{i} - \wcet{i}$. Then $\taskset$ is schedulable under \rms{} if
\begin{equation}\label{eq:linf-bound}
\utiltotal \le \frac{1 - \lVert \sigma \rVert_\infty}{2 + \lVert \sigma \rVert_\infty}.
\end{equation}
\end{corollary}
\begin{proof}
  We bound the left-hand side of~\eqref{eq:linear-per-task} for each $i$. Since $\sigma_i \ge 0$ and $\sigma_j \le s$, every coefficient satisfies $2 - \sigma_i + \sigma_j \le 2 + s$. Condition~\eqref{eq:linear-per-task} is therefore satisfied if
  \begin{equation*}
    \util{i} + (2 + s) \sum_{j \in \hp{i}} \util{j} \le 1 - \sigma_i.
  \end{equation*}
  Applying the bounds $\util{i} + (2 + s) \sum_{j \in \hp{i}} \util{j} \le (2 + s)\,\utiltotal$ and $\sigma_i \le s$ reduces this to $\utiltotal(2 + s) \le 1 - s$. Rearranging this inequality yields the claim.
\end{proof}

\subsection{An Improved Bound}

Throughout this subsection we use $s := \lVert \sigma \rVert_\infty$ and consider sporadic task sets with implicit deadlines, integer parameters and the natural jitter constraint. We show that the bound of \cref{cor:jitter-util-bound} is not tight. Its proof loses a constant factor in two places, namely in the linearization $\lceil x \rceil \le x + 1$ and in the estimate $\util{i} + 2\util{\hp{i}} \le 2\utiltotal$. At $s = 0$ the bound evaluates to $\tfrac12$, whereas the classical Liu--Layland bound gives $n(2^{1/n}-1) \ge \ln 2 \approx 0.6931$ for jitter-free task sets. We first prove a strictly stronger bound which in the jitter-free case is exactly the Liu--Layland bound.
The main idea is to replace the release jitter of an interfering task by a shortened period, which can only overestimate its interference.

\begin{lemma}\label{lem:jitter-elimination}
  Let $T > J \ge 0$. Then for all $w > 0$,
  \[
    \left\lceil \frac{w + J}{T} \right\rceil \le \left\lceil \frac{w}{T - J} \right\rceil.
  \]
\end{lemma}
\begin{proof}
  We distinguish two cases, which together cover all $w > 0$.\\
  Case 1: $0 < w < T - J$. Then $0 < w + J < T$ and $0 < w/(T-J) < 1$, so both ceilings equal $1$.\\
  Case 2: $w \ge T - J$. Comparing the arguments of the two ceilings,
  \[
    (w + J)(T - J) - wT = J(T - J - w) \le 0,
  \]
  hence, $\frac{w+J}{T} \le \frac{w}{T-J}$ and the claim follows from the monotonicity of the ceiling function.
\end{proof}
The lemma states that the worst-case interference of a jittered task $(C, T, T, J)$ is at most that of the jitter-free task $(C, T - J, T - J, 0)$ with the same execution time and shortened period $T - J$.
\jitterelimbound*
\begin{proof}
  Consider any task $\task{i}$ with demand function $g_i$ from~\eqref{eq:demand}. By \cref{lem:fixpoint} it suffices to find some $t \in (0, L_i]$ with $g_i(t) \le t$.
  By applying \cref{lem:jitter-elimination} to every interference term in the definition of $g_i(t)$ we get
  \[
    g_i(t) \le \wcet{i}
      + \sum_{j \in \hp{i}} \left\lceil \frac{t}{\period{j} - \jitter{j}} \right\rceil \wcet{j}
    \le \wcet{i}
      + \sum_{j \in \hp{i}} \left\lceil \frac{t}{(1-s)\period{j}} \right\rceil \wcet{j},
  \]
  where the second step uses $\period{j} - \jitter{j} = (1 - \sigma_j)\period{j} \ge (1-s)\period{j}$ and the fact that shrinking the denominator cannot decrease the ceiling. Now let $t = (1-s)u$ with $u \in (0, \period{i}]$ and substitute into the inequality. This $t$ satisfies the condition $t \in (0,L_i]$ as $t = (1-s)u \le (1-s)\period{i} \le (1-\sigma_i)\period{i} = L_i$. Dividing by $1-s$, the condition $g_i(t) \le t$ is implied by
  \begin{equation}\label{eq:scaled-tda}
    \frac{\wcet{i}}{1-s} + \sum_{j \in \hp{i}} \left\lceil \frac{u}{\period{j}} \right\rceil \frac{\wcet{j}}{1-s} \le u.
  \end{equation}
  Notice that Condition~\eqref{eq:scaled-tda} is exactly the sufficient schedulability condition of the jitter-free implicit-deadline task set $\taskset' = \{(\wcet{k}/(1-s),\, \period{k},\, \period{k},\, 0)\}_{k=1}^n$ under \rms{} (the execution times of this auxiliary task set need not be integral, which neither the Liu--Layland bound nor \cref{thm:rta-jitter} requires). The priority order of $\taskset'$ is the same as that of $\taskset$, since all periods are unchanged. The total utilization of $\taskset'$ is $\utiltotal/(1-s)$, which by hypothesis~\eqref{eq:jitter-elim-bound} is at most $n(2^{1/n}-1)$. By the Liu--Layland bound~\cite{Liu1973RMS}, $\taskset'$ is schedulable under \rms. By \cref{thm:rta-jitter} applied to $\taskset'$, the least fixpoint $u_i$ of the demand equation of task $i$ in $\taskset'$ then satisfies $u_i \le \period{i}$ and, being a fixpoint, meets~\eqref{eq:scaled-tda} with equality at $u = u_i$. Hence, $g_i((1-s)u_i) \le (1-s)u_i \le L_i$ for every task $\task{i}$ and $\taskset$ is schedulable.
\end{proof}

\begin{remark}\label{rem:domination}
  \cref{thm:jitter-elim-bound} is strictly stronger than \cref{cor:jitter-util-bound}: for every $s \in [0,1)$ and every $n \ge 1$,
  \[
    n(2^{1/n}-1) \ge \ln 2 > \frac12 \ge \frac{1}{2+s},
  \]
  hence, $(1-s)\,n(2^{1/n}-1) > \frac{1-s}{2+s}$. At $s = 0$ the bound simplifies to the Liu--Layland bound and is therefore tight in the jitter-free case.
\end{remark}
\Cref{fig:fixpoint-condition} illustrates why a single $t\in(0,L_i]$ with
$g_i(t)\le t$ suffices. \Cref{thm:discrete-jitter-test} uses $t=L_i$.
The proof of \cref{thm:jitter-elim-bound} uses $t=(1-s)u_i$, where $u_i$
is the least fixpoint for the scaled jitter-free task set. Applying the
utilization bound does not require computing $u_i$.

\subsection{Tightness of the Bound}\label{sec:jitter-bound-tightness}
\begin{figure}[!ht]
  \centering
  \begin{tikzpicture}[schedule, x=0.5cm]
  \def\panel#1{
    \schedrow[-10]{0}{10}{$\task{1}#1$};
    \schedrow[-10]{-1}{10}{$\task{2}#1$};
    \schedrow[-10]{-2}{10}{$\task{3}#1$};
    \schedrow[-10]{-3}{10}{\scriptsize\rms};
    \schedaxis{0}{-3};

    \schedjob{0}{0}{2}{blue!50};
    \schedrelease{0}{0};
    \schedjob{0}{6}{8}{blue!50};
    \schedrelease{0}{6};

    \schedjob{-1}{0}{2}{orange};
    \schedrelease{-1}{0};
    \schedjob{-1}{8}{10}{orange};
    \schedrelease{-1}{8};

    \schedjob{-2}{0}{3}{white};
    \schedrelease{-2}{0};
    \draw[densely dashed] (10,-1.7)--(10,-3.2);
    \foreach \x in {6,8,10} \schedtick{-3}{\x}{\small $\x$};

    \schedjob{-3}{0}{2}{blue!50};
    \schedjob{-3}{2}{4}{orange};
    \schedjob{-3}{4}{6}{white};
    \schedjob{-3}{6}{8}{blue!50};
    \schedjob{-3}{8}{10}{orange};
  }

  \panel{}

  \begin{scope}[shift={(0,-5.5)}]
    \panel{'}
    \schedtick{0}{-6}{$-6$};
    \schedtick{-1}{-8}{$-8$};
    \schedtick{-2}{-10}{$-10$};
  \end{scope}
\end{tikzpicture}
  \caption{Execution times $(2,2,3)$ and periods $(6,8,10)$ above.
  Below, the periods are $(12,16,20)$ and the jitters are $(6,8,10)$.
  Negative ticks mark first arrivals. Arrows mark releases. The first
  three rows in each panel show jobs at release. The \rms{} row shows
  execution. All releases in $[0,10)$ are preserved. Task $3$ receives
  only two units of execution before its deadline at $10$ in both panels.}
  \label{fig:tightness-construction}
\end{figure}
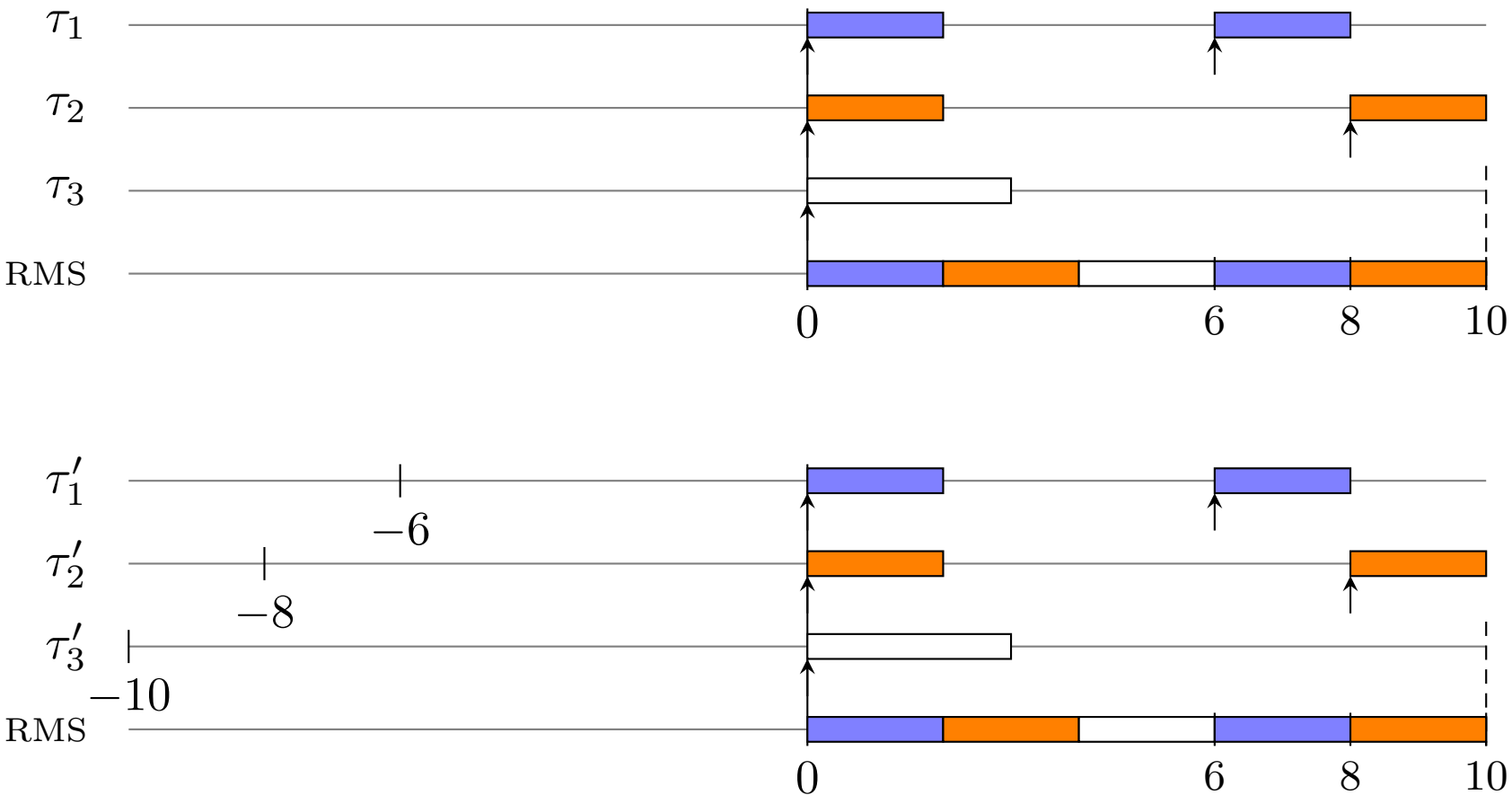

We now prove \cref{thm:jitter-elim-tight}, i.e., that \cref{thm:jitter-elim-bound} cannot be improved: for every $n \ge 2$ and every rational $s$ there are unschedulable task sets whose utilization exceeds $(1-s)\,n(2^{1/n}-1)$ by an arbitrarily small amount. 
The construction runs the proof of \cref{thm:jitter-elim-bound} backwards. 
We start from an integer version of the Liu and Layland task set, whose periods all lie within a factor of $2$ of each other. We stretch every period by the factor $1/(1-s)$ and give every task jitter $s$ times its new period, so that the new period minus the jitter equals the old period. By \cref{lem:equal-on-interval}, every higher-priority task then interferes with the lowest-priority task exactly as before. Thus, if the lowest-priority task misses its deadline before stretching, it also misses it afterwards, as illustrated in \cref{fig:tightness-construction}. At the same time, every jitter ratio equals $s$ and the utilization shrinks by the factor $1-s$. \Cref{lem:stretching} makes the stretching step precise and \cref{lem:ll-integer} provides an integer version of the extremal task set.

\begin{lemma}\label{lem:equal-on-interval}
    Let $T > J \geq 0.$ Then, for all $t$ with $0 < t \leq 2(T-J)$,
      \[
    \left\lceil \frac{t + J}{T} \right\rceil = \left\lceil \frac{t}{T - J} \right\rceil .
  \]
\end{lemma}
\begin{proof}
    Firstly, assume that $0 < t \leq T - J$. Then, $0 < t + J \leq T$ and $0 < t/(T-J) \leq 1$. So both ceilings are equal to $1$. Now assume that $T - J < t \leq 2(T-J)$. Then, $1 < t/(T-J) \leq 2$. Furthermore, $t + J > T$ and $t + J \leq 2T - J \leq 2 T$, so $1 < (t + J)/T \leq 2$ and both ceilings equal $2$.
\end{proof}

\begin{lemma}\label{lem:stretching}
  Let $\taskset = \{(\wcet{k},\, \period{k},\, \period{k},\, 0)\}_{k=1}^n$ be a jitter-free task set with implicit deadlines and $\period{1} \le \cdots \le \period{n} \le 2\period{1}$. Let $s \in [0,1)$ be such that $\period{k}' = \period{k}/(1-s)$ and $\jitter{k}' = s\,\period{k}'$ are integers for every $k$. Let $\taskset' = \{(\wcet{k},\, \period{k}',\, \period{k}',\, \jitter{k}')\}_{k=1}^n$. Then all parameters of $\taskset'$ are integers, $\taskset'$ satisfies the natural jitter constraint, $\sigma_k' = s$ and $\wcet{k}/\period{k}' = (1-s)\,\wcet{k}/\period{k}$. Furthermore, $\task{n}'$ is schedulable in $\taskset'$ if and only if $\task{n}$ is schedulable in $\taskset$.
\end{lemma}
\begin{proof}
  We have $\period{k}' - \jitter{k}' = (1-s)\period{k}' = \period{k}$, so the jitter constraint $\jitter{k}' \le \period{k}' - \wcet{k}$ is equivalent to $\wcet{k} \le \period{k}$, which holds for $\taskset$. The periods are scaled by the same factor, so the priority order is unchanged. Moreover, $\sigma_k' = s$ and $\wcet{k}/\period{k}' = (1-s)\,\wcet{k}/\period{k}$.
  The effective deadlines satisfy $L_n'= \period{n}' - \jitter{n}' = \period{n}=L_n$. Let $g_n$ and $g_n'$ be the demand functions~\eqref{eq:demand} of $\task{n}$ and $\task{n}'$, respectively. For $t \in (0, L_n]$ and $j < n$ we have $t \le \period{n} \le 2\period{1} \le 2\period{j} = 2(\period{j}' - \jitter{j}')$, so \cref{lem:equal-on-interval} gives
  \[
    \left\lceil \frac{t + \jitter{j}'}{\period{j}'} \right\rceil = \left\lceil \frac{t}{\period{j}} \right\rceil .
  \]
  Hence, $g_n(t) = g_n'(t)$ for all $t \in (0, L_n]$ and the claim follows from \cref{lem:fixpoint}.
\end{proof}

The extremal task set of Liu and Layland has irrational periods $2^{(k - 1)/n}$ for $k>1$,
so we construct an integer version. We also need all periods to be multiples of a given integer $d$, so that the stretched periods of \cref{lem:stretching} are integers.
\begin{lemma}\label{lem:ll-integer}
  Let $n \ge 2$ and $d \ge 1$ be integers and let $\varepsilon > 0$. There exists a jitter-free task set $\taskset' = \{(\wcet{k}',\, \period{k}',\, \period{k}',\, 0)\}_{k=1}^n$ with implicit deadlines and integer parameters, such that every $\period{k}'$ is a multiple of $d$, $\period{1}' < \cdots < \period{n}' < 2\period{1}'$, $\task{n}'$ is not schedulable and $\utiltotal(\taskset') < n(2^{1/n}-1) + \varepsilon$.
\end{lemma}
\begin{proof}
  Let $\period{k} = 2^{(k-1)/n}$, $\wcet{k} = \period{k+1} - \period{k}$ for $k < n$ and $\wcet{n} = 2\period{1} - \period{n}$ be the instance of Liu and Layland \cite{Liu1973RMS}. Liu and Layland show that its utilization is $n(2^{1/n}-1)$ and that $\task{n}$ misses its deadline as soon as $\wcet{n}$ is increased. For an integer $N$, we scale all parameters by $N$ and round them to integers in the direction that makes scheduling harder:
  \[
    \wcet{k}' = \lceil N\wcet{k} \rceil \text{ for } k < n, \qquad \wcet{n}' = \lceil N\wcet{n} \rceil + 1, \qquad \period{k}' = d \lfloor N\period{k}/d \rfloor .
  \]
  In the unrounded instance, the demand starts at $\period{1}$ and
  increases by $\period{k+1}-\period{k}$ just after each $\period{k}$
  with $1\le k<n$. Thus $g_n(u)\ge u$ for $0<u\le\period{n}$.
  For all sufficiently large $N$, the period order is preserved and all
  rounded periods are positive. Rounding higher-priority periods down and
  execution times up cannot decrease demand. The extra unit for task $n$
  makes the inequality strict. For $0<t\le\period{n}'\le N\period{n}$ we have
  \[
    g_n'(t)\ge N g_n(t/N)+1\ge t+1.
  \]
  By \cref{lem:fixpoint}, the rounded task $\task{n}'$ misses its deadline.
  The rounding changes every execution time by at most $2$ and every period by at most $d$, so $\wcet{k}'/N \to \wcet{k}$ and $\period{k}'/N \to \period{k}$ as $N \to \infty$. Since $\period{1} < \cdots < \period{n} < 2\period{1}$ and $\wcet{k} < \period{k}$, for large $N$ we have $\period{1}' < \cdots < \period{n}' < 2\period{1}'$, $\wcet{k}' \le \period{k}'$ and $\utiltotal(\taskset') < n(2^{1/n}-1) + \varepsilon$.
\end{proof}

\jitterelimtight*
\begin{proof}
  Write $s = p/q$ with integers $0 \le p < q$. Apply \cref{lem:ll-integer}
  with $d=q-p$ and denote its output by
  $\taskset = \{(\wcet{k},\, \period{k},\, \period{k},\, 0)\}_{k=1}^n$.
  Every $\period{k}$ is a multiple of $q - p$, so $\period{k}' = \period{k}/(1-s) = q\,\period{k}/(q-p)$ and $\jitter{k}' = s\,\period{k}' = p\,\period{k}/(q-p)$ are integers. Since $\period{1} < \cdots < \period{n} < 2\period{1}$, \cref{lem:stretching} applies to $\taskset$ and $s$. The task set $\taskset' = \{(\wcet{k},\, \period{k}',\, \period{k}',\, \jitter{k}')\}_{k=1}^n$ therefore has implicit deadlines and integer parameters, satisfies the natural jitter constraint and has $\sigma_k' = s$ for every $k$, so its maximum jitter ratio is $s$. Since $\task{n}$ is unschedulable in $\taskset$, $\task{n}'$ is unschedulable in $\taskset'$. The total utilization of $\taskset'$ is
  \[
    \sum_{k=1}^{n} \frac{\wcet{k}}{\period{k}'} = (1-s) \sum_{k=1}^{n} \frac{\wcet{k}}{\period{k}} < (1-s)\bigl(n(2^{1/n}-1) + \varepsilon\bigr) \le (1-s)\,n(2^{1/n}-1) + \varepsilon,
  \]
  which proves the claim.
\end{proof}

\section{Conclusion}
\label{sec:conclusion}
This paper addresses the question whether utilization-based schedulability
tests for \rms{} survive release jitter for sporadic tasks on a single
preemptive processor. The key idea is to pair the utilization with the maximum
jitter ratio $s = \lVert \sigma \rVert_\infty$ and to exchange the jitter of an
interfering task for a shorter period (\cref{lem:jitter-elimination}). This
exchange turns a task set with jitter into a jitter-free one, so that the
Liu--Layland bound applies again.
Under release jitter, task sets of arbitrarily small utilization can miss a
deadline, even with harmonic periods. Moreover, the decision problem is weakly
$\NP$-complete for every fixed rational utilization bound $c > 0$, even if
at most one task has nonzero jitter
(\cref{cor:weakly-np-complete}), whereas without jitter $\ln 2$ separates the
polynomially decidable from the $\NP$-hard instances~\cite{Ekberg2020NPhard}.
On the positive side, every task set with $\utiltotal \le (1-s)\,n(2^{1/n}-1)$
is schedulable, which is the Liu--Layland bound at $s = 0$. Conversely,
\cref{thm:jitter-elim-tight} shows that this bound is tight for every $n \ge 2$
and every rational $s$.
As $s$ approaches $1$, the guaranteed utilization tends to zero. A task set
above the bound may still be schedulable. In that case the per-task
test of \cref{thm:linearJitter} or the exact analysis of \cref{thm:rta-jitter}
can provide further information. 

Our $\NP$-hardness reduction shows how
jitter relates to constrained deadlines. For the lowest-priority task, release
jitter $\jitter{n}$ acts exactly like the deadline $\period{n} - \jitter{n}$.
For a higher-priority task, jitter can also increase interference on
lower-priority tasks.
Our results have some limitations. All bounds assume implicit deadlines,
independent tasks and a single processor, so constrained deadlines, blocking
and multiprocessors are outside their scope. The global bounds in
\cref{cor:jitter-util-bound,thm:jitter-elim-bound} use only the largest
jitter ratio, so one task with a large ratio can lower both global bounds for
the whole task set. Our results are also
purely analytical, and we have not measured how many schedulable task sets
each test rejects.

\subsection*{Open Questions}
The first question concerns the complexity for a bounded jitter ratio. The
reduction in \cref{thm:np-hard-jitter} gives no control over $s$. Consider a
fixed rational $s \in (0,1)$ and task sets with
$\lVert \sigma \rVert_\infty \le s$ and $\utiltotal \le c$. For
$c \le (1-s)\ln 2$, all of them are schedulable by \cref{thm:jitter-elim-bound}.
For $c > \ln 2$, the problem is $\NP$-hard already without
jitter~\cite{Ekberg2020NPhard}. Our results do not settle the range
$(1-s)\ln 2 < c \le \ln 2$. Does $(1-s)\ln 2$ separate the polynomially
decidable from the $\NP$-hard instances, as $\ln 2$ does for $s = 0$? The problem might become easier if at most one task may have jitter. The
construction behind \cref{thm:jitter-elim-tight} gives every task the jitter
ratio $s$, so in this case schedulability might be guaranteed even for
utilizations above $(1-s)\ln 2$.

The second question is which utilization bound is best possible for a given
vector $\sigma$ of jitter ratios in priority order. The per-task test of
\cref{thm:linearJitter} uses the individual ratios, but we do not know how far
it is from optimal. \Cref{thm:jitter-elim-tight} answers the question only if
all ratios are equal and rational.
It would also be interesting to see what happens when the hyperbolic bound of
Bini, Buttazzo and Buttazzo~\cite{Bini2003Hyperbolic} is extended to release
jitter. Finally, the tests could be compared empirically on random
task sets with prescribed utilization and jitter ratios. The exact analysis of
\cref{thm:rta-jitter} provides the number of schedulable task sets as a
reference. Comparing it with \cref{thm:discrete-jitter-test,thm:linearJitter,thm:jitter-elim-bound}
would show how many of them each sufficient test rejects.

\section*{AI Disclosure}
We used Claude Opus 5.5 to create the TikZ code for the figures, following their own specifications 
and to check and improve grammar, spelling and sentence structure. The AI was not used to come up with ideas, 
results or proofs. All scientific content is our own work. 
We as the authors checked all AI-assisted parts and take full responsibility for the entire content.

\bibliography{bibliography}




\end{document}